\documentclass[aps,prb,reprint,twocolumn,superscriptaddress,showpacs,floatfix]{revtex4-2}

\usepackage{graphicx}
\usepackage{lmodern}
\usepackage{subcaption}
\usepackage{amsmath,amsfonts,amssymb}
\usepackage{dcolumn}
\usepackage{bm}
\usepackage{hyperref}
\usepackage{booktabs}

\begin{document}

\title{Automated extraction of the Curie temperature and critical exponents within a standardised global scaling optimisation framework}

\author{Zhaojie Cheng}
\email{zc445@cam.ac.uk, amilcar.bedoya@uv.es}
\affiliation{Department of Materials Science and Metallurgy, University of Cambridge, Cambridge, UK}
\affiliation{Institute of Molecular Science (ICMol), Universitat de Valencia, Valencia, Spain}

\author{Calisa Carolina da Silva Dias de Oliveira}
\affiliation{Institute of Molecular Science (ICMol), Universitat de Valencia, Valencia, Spain}

\author{Pradyumna Bawankule}
\affiliation{Institute of Molecular Science (ICMol), Universitat de Valencia, Valencia, Spain}

\author{Amilcar Bedoya-Pinto\textsuperscript{*}}
\affiliation{Institute of Molecular Science (ICMol), Universitat de Valencia, Valencia, Spain}

\begin{abstract}

High-throughput magnetometry produces large sets of magnetisation isotherms, yet the extraction of the Curie temperature $T_c$, critical exponents $\beta$ and $\gamma$, and the low-field cutoff $B_c$ often remains sensitive to subjective analysis choices.
We introduce an open-source Python framework that standardises magnetic critical-behaviour analysis through a physics-constrained self-consistent workflow with explicit uncertainty quantification.
The workflow determines $T_c$ using a Kouvel--Fisher analysis and subsequently optimises a global scaling-collapse objective with $T_c$ fixed, which mitigates trade-offs between temperature and exponents.
Uncertainty is quantified using bootstrap resampling and Metropolis--Hastings Markov chain Monte Carlo sampling.
Optional modules implement Gaussian-process scoring of scaling behaviours, universality diagnostics, and Maxwell-relation magnetocaloric-effect analysis.
Benchmarks across eight bulk and layered magnetic systems recover literature transition temperatures and reveal non-ideal paramagnetic backgrounds in a dual-phase alloy.
The resulting pipeline reduces analyst-dependent variability, improves reproducibility, and provides database-ready critical parameters for high-throughput magnetic materials research.

\end{abstract}

\maketitle

\section{Introduction}
Magnetic phase transitions are central to magnetocaloric refrigeration \cite{GschneidnerPecharsky2000}. Magnetic order also controls spin-dependent transport in spintronic devices, including magnetic sensors \cite{Fert2008}.
Contemporary materials investigations increasingly generate large collections of magnetisation isotherms, for example through combinatorial synthesis routines, the evaluation of thin-film libraries, and rapid screening of novel crystals.
In many studies, however, the extraction of the Curie temperature $T_c$ and the associated critical exponents remains dependent on interactive plotting and analyst judgement.
Small differences in the selection of field and temperature windows can therefore yield divergent parameter estimates for identical raw data.
This variability limits direct comparison across laboratories and complicates the construction of reliable, machine-readable magnetic materials databases.

A common starting point for ferromagnetic critical behaviour is the modified Arrott plot derived from the Arrott--Noakes equation of state \cite{ArrottNoakes1967}.
This approach requires identification of a high-field region that is well described by a straight line at each temperature \cite{Pradhan2025CrTe}.
Because experimental isotherms often remain curved across much of the accessible field range, purely visual window selection can conceal systematic effects from instrumental backgrounds or secondary magnetic phases.
The Kouvel--Fisher method reduces subjectivity, but it is frequently combined with manual filtering decisions or window selection \cite{KouvelFisher1964}.

The definition of a low-field cutoff provides a further source of inconsistency.
Low-field data can be dominated by demagnetisation, domain-wall motion, and additional magnetic phases, and its inclusion in high-field regressions can bias both intercepts and exponents.
Automated identification of $B_c$ using quantitative scoring across candidate cutoffs provides a reproducible alternative to manual selection.
Such a procedure is particularly valuable for high-throughput studies.

A second limitation is the treatment of uncertainty.
Many reports provide a single value for each exponent, even though universality-class assignment and cross-material comparisons require uncertainties \cite{PelissettoVicari2002}.
When temperature sampling is coarse or the field range is limited, the relevant parameters can be weakly identifiable and the analysis should reflect this limitation explicitly.
A practical pipeline should therefore provide confidence intervals or posterior distributions, rather than point estimates.
This requirement also serves as a diagnostic of data quality and model adequacy.

This work presents an open-source Python framework that standardises magnetic critical-scaling analysis by coupling a physics-constrained self-consistent workflow to explicit uncertainty quantification.
The pipeline removes manual window selection by implementing objective rules for high-field fitting and by optimising a global scaling-collapse cost function.
The Curie temperature is obtained from an iterative modified Arrott and Kouvel--Fisher loop, after which $T_c$ is held fixed while $\beta$ and $\gamma$ are refined, reducing degeneracy between temperature and exponents.
Statistical uncertainty is quantified using bootstrap resampling and Metropolis--Hastings Markov chain Monte Carlo (MCMC) sampling \cite{Metropolis1953,Hastings1970}.
Optional modules provide Gaussian-process scoring of scaling collapses, equation-of-state diagnostics, and Maxwell-relation magnetocaloric-effect analysis \cite{RasmussenWilliams2006,GuidaZinnJustin1997,Campostrini2002,PecharskyGschneidner2001,FrancoConde2008}.
By standardising the analysis and producing reproducible outputs, the framework supports quantitative comparison across materials and facilitates high-throughput data curation.

\begin{figure*}[!t]
\centering
\includegraphics[width=\textwidth]{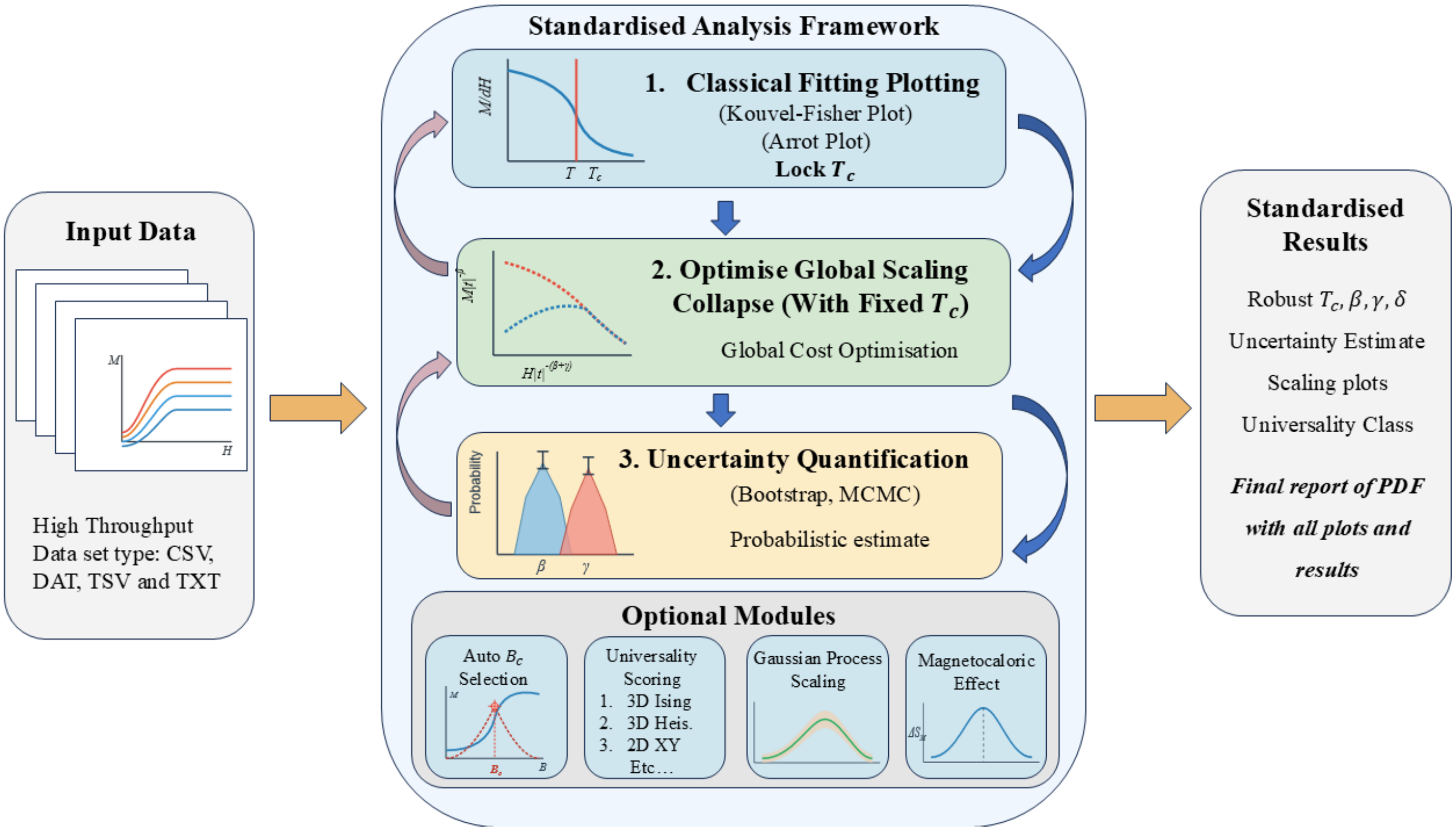}
\caption{Workflow of the automated framework. The workflow comprises data ingestion and preprocessing, an iterative modified Arrott and Kouvel--Fisher loop that determines $T_c$, optimisation of the scaling-collapse objective with $T_c$ fixed, and uncertainty quantification.}
\label{fig:workflow}
\end{figure*}

\section{Results}

\subsection{Framework overview}

The framework takes a set of magnetisation isotherms as input.
Input routines parse common tabular formats and, when required, split multi-temperature files into independent isotherms.
Preprocessing removes non-finite values and retains the positive-field branch to avoid data folding during subsequent transformations.
The low-field cutoff is selected automatically by scanning candidate cutoffs expressed as fractions of the maximum applied field.
Each candidate is scored using quantitative measures of linearity and stability of extrapolated intercepts across temperatures.
This step filters out low-field data dominated by demagnetisation and domain processes and provides a consistent field range for critical-scaling analysis.

The core analysis is implemented as a self-consistent loop coupling modified Arrott analysis to the Kouvel--Fisher method \cite{KouvelFisher1964}.
For each isotherm, the framework constructs a modified Arrott plot and performs high-field linear regression.
The fitting window is chosen automatically by testing a set of high-field inclusion windows and selecting the window with the highest coefficient of determination, subject to a positive-slope constraint.
From the fitted intercepts, the temperature dependence of the spontaneous magnetisation and the inverse initial susceptibility is extracted.
Kouvel--Fisher fits are then performed separately below and above the transition, which yields $T_c$, $\beta$, and $\gamma$ from intercepts and slopes.
After convergence, the value of $T_c$ obtained from the Kouvel--Fisher analysis is fixed for subsequent optimisation.
Fixing $T_c$ suppresses trade-offs between $T_c$, $\beta$, and $\gamma$ and improves numerical stability.

With $T_c$ fixed, the framework refines $\beta$ and $\gamma$ by minimising a global scaling-collapse cost.
The cost is evaluated in a signed logarithmic coordinate system and quantifies the scatter of scaled data around the median within adaptive bins.
Each run produces a standard set of diagnostic plots and a summary table, enabling consistent reporting across samples.
Uncertainty is estimated using bootstrap resampling and Metropolis--Hastings sampling \cite{Metropolis1953,Hastings1970}.
Optional modules provide Gaussian-process scoring of scaling collapses, equation-of-state diagnostics, and Maxwell-relation magnetocaloric-effect analysis \cite{RasmussenWilliams2006,GuidaZinnJustin1997,Campostrini2002,PecharskyGschneidner2001,FrancoConde2008}.
These modules support automated quality control and universality assessment in high-throughput datasets.

\begin{figure*}[t]
    \centering
    \includegraphics[width=\textwidth]{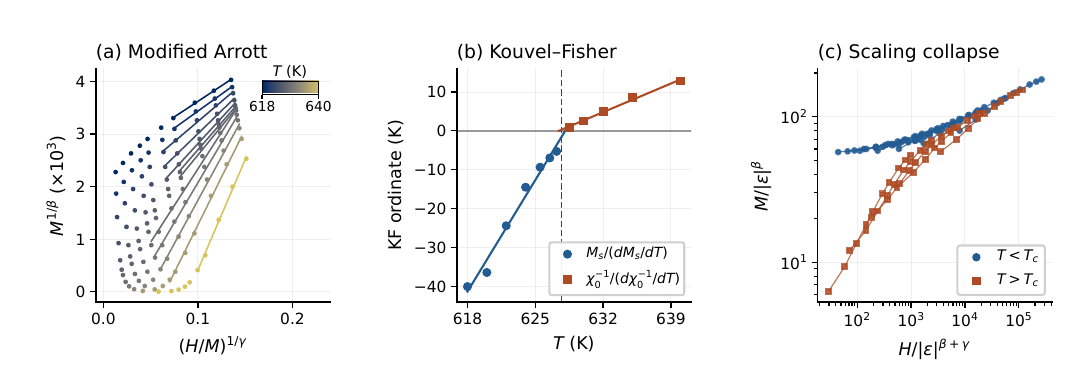}
    \caption{Modified Arrott, Kouvel--Fisher, and scaling plots for 12 Ni magnetisation isotherms from 618 to 640~K. The modified Arrott analysis uses fixed exponents $\beta=0.34$ and $\gamma=1.41$. (a) Modified Arrott coordinates, with lines over the selected high-field fits. (b) Kouvel--Fisher ordinates and linear fits for the spontaneous magnetisation and the inverse initial susceptibility. The dashed line marks the benchmark value $T_c^{\mathrm{KF}}=627.7$~K in Table~\ref{tab:lit8}. (c) Scaling collapse plotted at that fixed temperature, with $\epsilon=(T-T_c)/T_c$.}
    \label{fig:worked_example}
\end{figure*}

Figure~\ref{fig:worked_example} follows the same experimental isotherms through the modified Arrott fits, the Kouvel--Fisher estimate of $T_c$, and the final scaling collapse with $T_c$ fixed.

\subsection{Validation with multiple examples}

\begin{figure*}[t]
        \centering
        \begin{subfigure}[b]{0.68\textwidth}
            \centering
            \includegraphics[width=\linewidth]{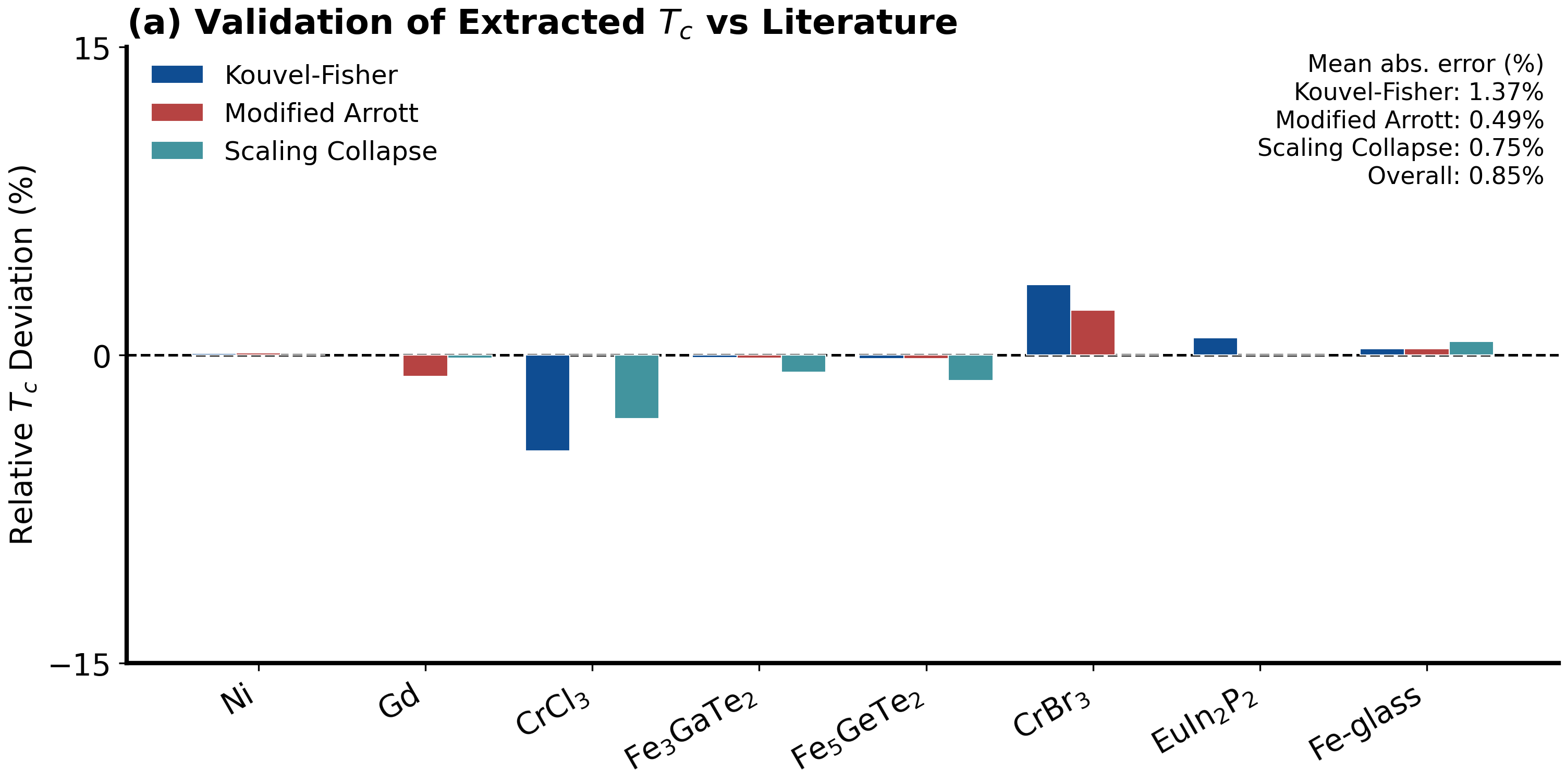}
            \caption{Validation of extracted $T_c$ against literature values.}
            \label{fig:sub_a}
        \end{subfigure}
    \hfill
    \begin{subfigure}[b]{0.68\textwidth}
        \centering
            \includegraphics[width=\linewidth]{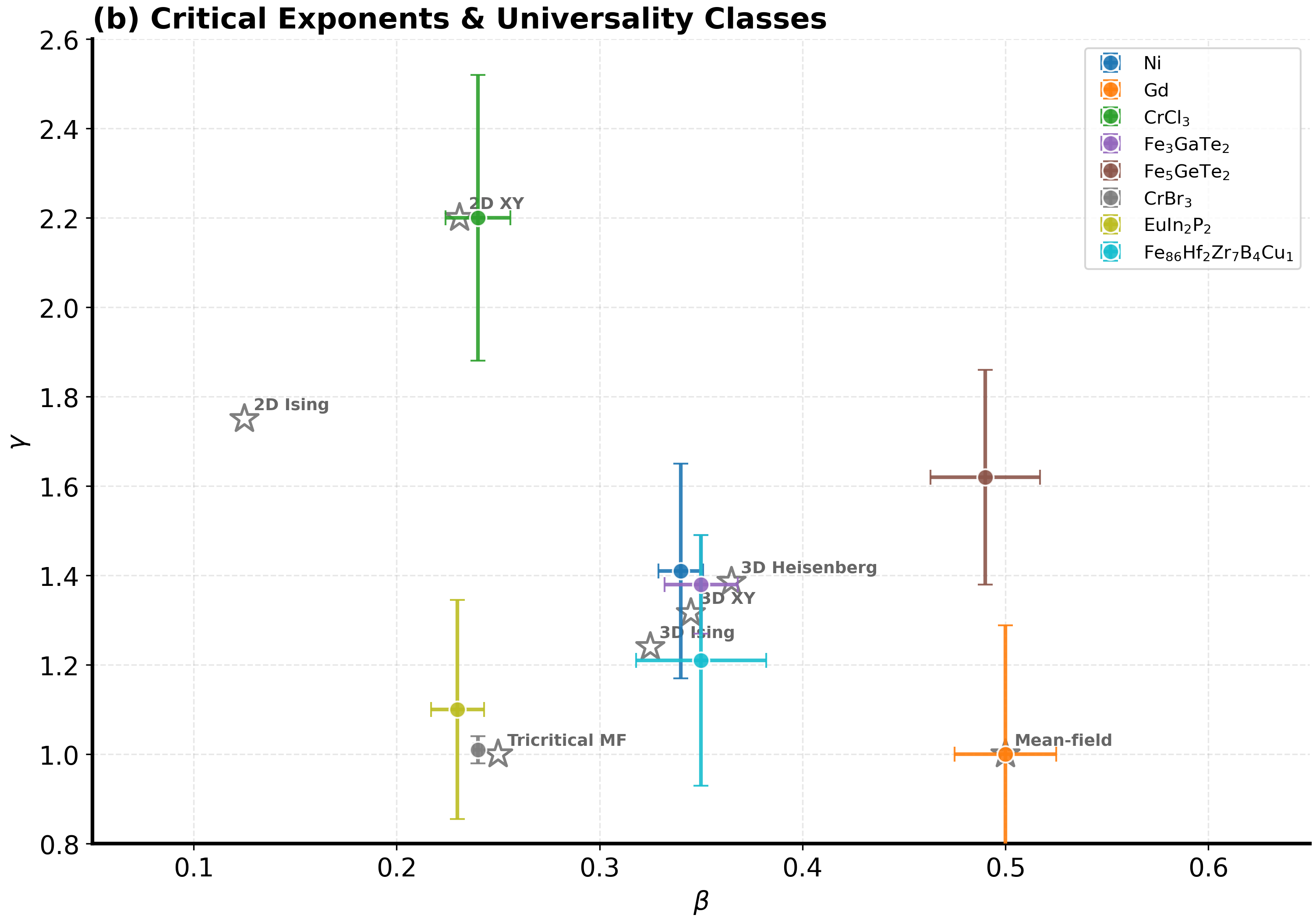}
            \caption{Critical exponents and associated universality-class map.}
            \label{fig:sub_b}
        \end{subfigure}
        \caption{Benchmark outputs for representative materials analysed by the framework.}
        \label{fig:benchmark}
    \end{figure*}

We validate the automated pipeline on well-studied magnetic systems spanning bulk metals, metallic glasses, and van der Waals magnets, without modifications to the core implementation. Figure~\ref{fig:benchmark} compares the extracted transition temperatures and critical exponents across these systems.
Nickel provides a benchmark because the Arrott--Noakes equation of state and associated scaling analyses have been examined extensively in early work \cite{ArrottNoakes1967,KouvelComly1968}.
Table \ref{tab:lit8} compares $T_c$ obtained from three automated routes: the Kouvel--Fisher intercept, intercept crossing in the modified Arrott analysis, and scaling-collapse optimisation with discrete $T_c$ candidates.
For Ni, all three estimates agree closely with the literature value and provide a basic internal consistency check.
Comparable agreement is obtained for the remaining validation systems, within the resolution limits set by the experimental temperature grid.

The validation set includes a two-dimensional XY benchmark based on monolayer CrCl$_3$ \cite{BedoyaPinto2021}.
The isotherms were measured by X-ray magnetic circular dichroism. Their geometry and signal level differ from those of conventional bulk measurements and provide a stringent test of numerical stability at low $T_c$.
The extracted exponents, together with their uncertainty estimates, are consistent with expectations for 2D XY behaviour.

Additional examples include layered ferromagnets and metallic glasses with diverse transition temperatures and reported universality classes.
Fe$_3$GaTe$_2$ and Fe$_5$GeTe$_2$ represent van der Waals ferromagnets near and above room temperature \cite{Algaidi2024,Liang2024Fe5GeTe2}.
CrBr$_3$ and EuIn$_2$P$_2$ provide lower-temperature systems in which tricritical mean-field behaviour has been reported \cite{Lin2025CrBr3,Ain2025}.

The metallic-glass system Fe$_{86}$Hf$_2$Zr$_7$B$_4$Cu$_1$ provides an additional test in which critical scaling is linked to the magnetocaloric response \cite{Vinod2025FeGlass}.

\begin{figure*}[!t]
    \centering
    \includegraphics[width=\textwidth]{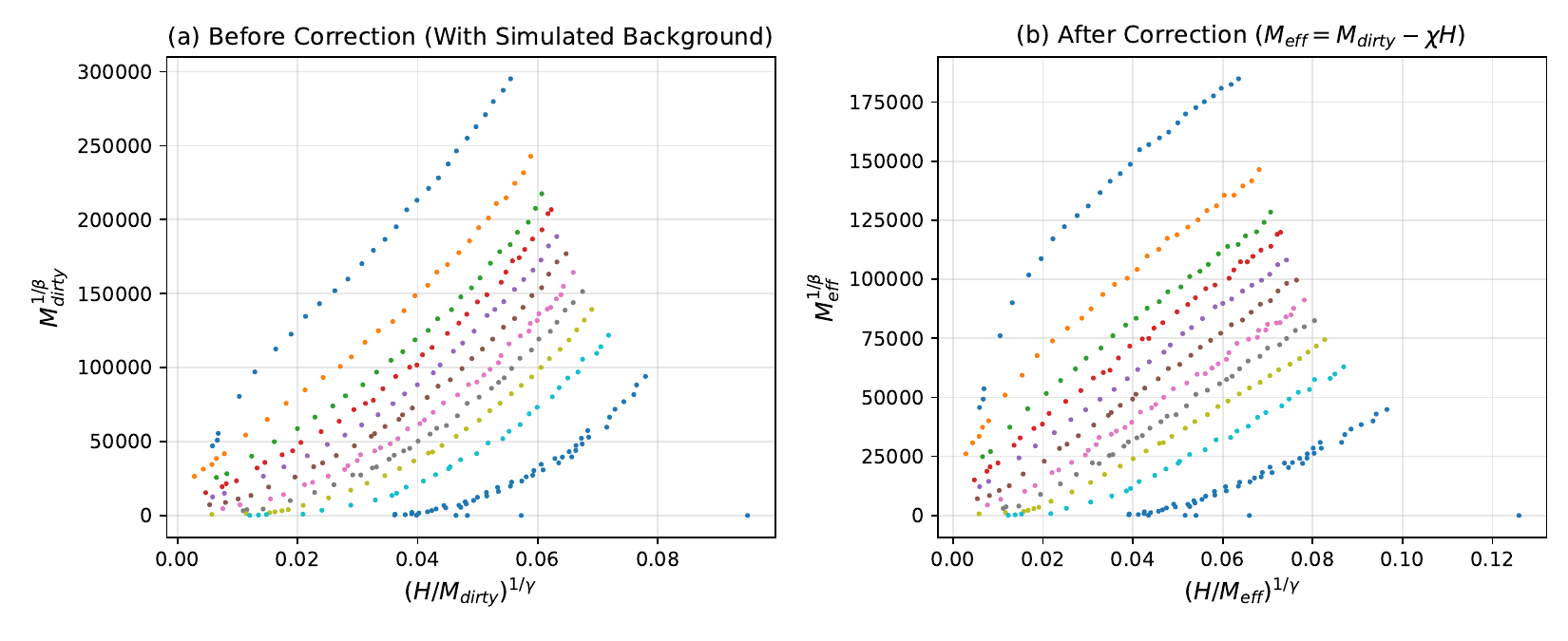}
    \caption{Diagnostic correction for non-ideal data. A synthetic paramagnetic background term ($\chi H$) is added to isotherms of a dual-phase metallic glass (Fe$_{86}$Hf$_2$Zr$_7$B$_4$Cu$_1$). (a) Without correction, the modified Arrott plot develops downward curvature at high fields, which biases exponent extraction. (b) After subtraction of the linear background term ($M_{\mathrm{eff}} = M_{\mathrm{dirty}} - \chi H$), the high-field region becomes more nearly parallel across temperatures.}
    \label{fig:diagnostic}
\end{figure*}

Beyond reproducing reference values, the framework is designed to identify datasets that deviate from ideal scaling behaviour.
A relative-slope diagnostic is computed from high-field fits in the modified Arrott analysis and combined with scaling-collapse quality to form a quantitative universality score.
To illustrate this diagnostic, we add a synthetic paramagnetic contribution $\chi H$ to the measured isotherms of the dual-phase alloy.
If this background is not removed, the high-field regressions drift systematically and the scaling-collapse objective deteriorates, leading to inconsistent fitted exponents.
This degradation is captured automatically through a poor collapse cost and through a degraded universality score.
A simple correction is obtained by subtracting a linear background term, with the susceptibility estimated from the high-temperature regime.
After subtraction, the high-field behaviour becomes closer to linear, the collapse improves, and the fitted exponents return to a physically plausible range.
Figure \ref{fig:diagnostic} contrasts the modified Arrott analysis before and after background subtraction and illustrates the use of automated diagnostics for quality control.

\begin{table*}[t]
\centering
\caption{Validation set used to benchmark the framework.
$T_c^{\mathrm{lit}}$ denotes the literature value.
$T_c^{\mathrm{KF}}$ is determined from the Kouvel--Fisher intercept and $T_c^{\mathrm{Arrott}}$ is obtained from intercept crossing in the modified Arrott analysis.
$T_c^{\mathrm{col}}$ is obtained from scaling-collapse optimisation with discrete $T_c$ candidates.}
\label{tab:lit8}
\begin{tabular}{r l c c c c l}
\toprule
\# & Material & $T_c^{\mathrm{lit}}$ (K) & $T_c^{\mathrm{KF}}$ (K) & $T_c^{\mathrm{Arrott}}$ (K) & $T_c^{\mathrm{col}}$ (K) & Notes \\
\midrule
1 & Ni \cite{KouvelComly1968} & 627.2 & 627.7 & 627.7 & 627.2 & 3D Heisenberg \\
2 & Gd \cite{KaulSrinath2000Gd} & 292.4 & N/A & 289.4 & 292.0 & effective 3D XY \\
3 & CrCl$_3$ \cite{BedoyaPinto2021} & 12.9 & 12.3 & 12.9 & 12.5 & 2D XY \\
4 & Fe$_3$GaTe$_2$ \cite{Algaidi2024} & 358.0 & 357.6 & 357.5 & 355.0 & 3D Heisenberg \\
5 & Fe$_5$GeTe$_2$ \cite{Liang2024Fe5GeTe2} & 284.5 & 284.0 & 284.0 & 281.0 & 3D Heisenberg \\
6 & CrBr$_3$ \cite{Lin2025CrBr3} & 32.0 & 33.1 & 32.7 & 31.0 & tricritical mean field \\
7 & EuIn$_2$P$_2$ \cite{Ain2025} & 24.2 & 24.0 & 24.0 & 24.0 & tricritical mean field \\
8 & Fe$_{86}$Hf$_2$Zr$_7$B$_4$Cu$_1$ \cite{Vinod2025FeGlass} & 298.0 & 298.9 & 298.9 & 300.0 & 3D Heisenberg \\
\bottomrule
\end{tabular}
\end{table*}

\section{Discussion}

The framework reduces analyst-dependent variability in magnetic critical-scaling analysis by replacing visual heuristics with explicit numerical rules.
The low-field cutoff and high-field fitting windows are selected by objective criteria, and scaling quality is evaluated using a quantitative collapse cost.
The Curie temperature is obtained from Kouvel--Fisher analysis and held fixed during the final optimisation of $\beta$ and $\gamma$, which reduces degeneracy between parameters.
As a result, processing of identical raw data yields identical parameter estimates, which supports comparison across instruments and laboratories.

Bootstrap resampling captures sensitivity to instrumental noise and to discrete sampling of the applied field.
Metropolis--Hastings sampling produces posterior distributions over the parameter space and is particularly valuable when different universality classes yield overlapping exponent ranges or when data quality leads to weak constraints.
In such cases, probability distributions discourage the reporting of spuriously precise point estimates and provide a transparent statement of uncertainty.

The current implementation assumes a single dominant second-order phase transition.
Materials with strong first-order transitions, competing phases, or field-dependent crossover phenomena can yield numerically converged exponents that are not physically meaningful.
Future developments should incorporate explicit model-selection criteria for multi-phase behaviour and more systematic treatment of corrections to scaling. Where the negative-field branch is available, analysing it separately would provide an independent check on the extracted parameters.

\section{Methods}

\subsection{Physics model}

The analysis is based on the Arrott--Noakes formulation of the magnetic equation of state \cite{ArrottNoakes1967}:
\begin{equation}
\left(\frac{H}{M}\right)^{1/\gamma} = a \left(T - T_c\right) + b M^{1/\beta},
\end{equation}
where $a$ and $b$ are material-dependent constants.
High-field linear regressions in the modified Arrott representation yield the spontaneous magnetisation $M_s(T)$ and the inverse initial susceptibility $\chi_0^{-1}(T)$.
These quantities are then analysed using the Kouvel--Fisher relations \cite{KouvelFisher1964}:
\begin{equation}
\frac{M_s(T)}{\mathrm{d}M_s(T)/\mathrm{d}T} = \frac{T - T_c}{\beta}, \qquad
\frac{\chi_0^{-1}(T)}{\mathrm{d}\chi_0^{-1}(T)/\mathrm{d}T} = \frac{T - T_c}{\gamma}.
\end{equation}
The exponent of the critical isotherm is obtained from the Widom relation $\delta = 1 + \gamma/\beta$, which provides an internal consistency check \cite{Widom1964}.

\subsection{Data ingestion and preprocessing}

Input files are parsed with support for comment lines and mixed delimiters.
Structured tabular formats are read directly, with a numeric-token fallback used when header-based parsing fails.
Magnetic-field units are inferred from available metadata (for example column headings) and converted to a single internal representation.
Isotherms are sorted by temperature, and repeated temperatures across files are retained as independent curves for batch processing.
Preprocessing removes non-finite values and retains the positive-field branch of each hysteresis loop.
This prevents folding artefacts when logarithmic transformations are applied in the scaling and Gaussian-process modules.

\subsection{Cutoff suggestion, linear fit selection, and equation of state diagnostics}

The low-field cutoff is identified by evaluating a predefined grid of candidate cutoffs expressed as fractions of the maximum applied field.
For each candidate cutoff, the engine performs high-field linear fits and computes a score based on data linearity and cross-isotherm stability of the extrapolated intercepts.
The candidate that maximises the composite score defines the low-field cutoff.

For each isotherm above the selected cutoff, the framework tests a set of high-field inclusion windows.
Ordinary least-squares regression is applied to each window, and the final window is selected by maximising the coefficient of determination subject to a positive-slope constraint.
An optional diagnostic module evaluates the equation of state using parametric forms for mean-field, Ising, and Heisenberg models \cite{GuidaZinnJustin1997,Campostrini2002}.
The module fits non-universal scale factors and an effective transition temperature by minimising a logarithmic error metric between predicted and measured magnetic fields.
This diagnostic flags datasets in which individually extracted exponents are inconsistent with a globally fitted equation of state.

\subsection{Scaling collapse objective}

The global scaling-collapse objective is evaluated in a signed logarithmic space to balance the effective statistical weighting between low-field and high-field regimes. Figure~\ref{fig:worked_example}(c) shows the resulting collapse in scaled field and magnetisation coordinates. Additional collapse plots for three CrCl$_3$ samples are shown in Figs.~A2(b)--A4(b) of the separate Appendix.
The engine computes a continuously binned cost function using the statistical median and the median absolute deviation.
The algorithm defaults to 120 statistical bins and applies adaptive clipping to prevent ill-defined bins.
The cost function is minimised using the Nelder--Mead simplex method.
Parameter bounds restrict $\beta$ to the range $[0.05, 1.2]$ and $\gamma$ to the range $[0.2, 3.5]$.

\begin{figure}[t]
    \centering
    \includegraphics[width=\linewidth]{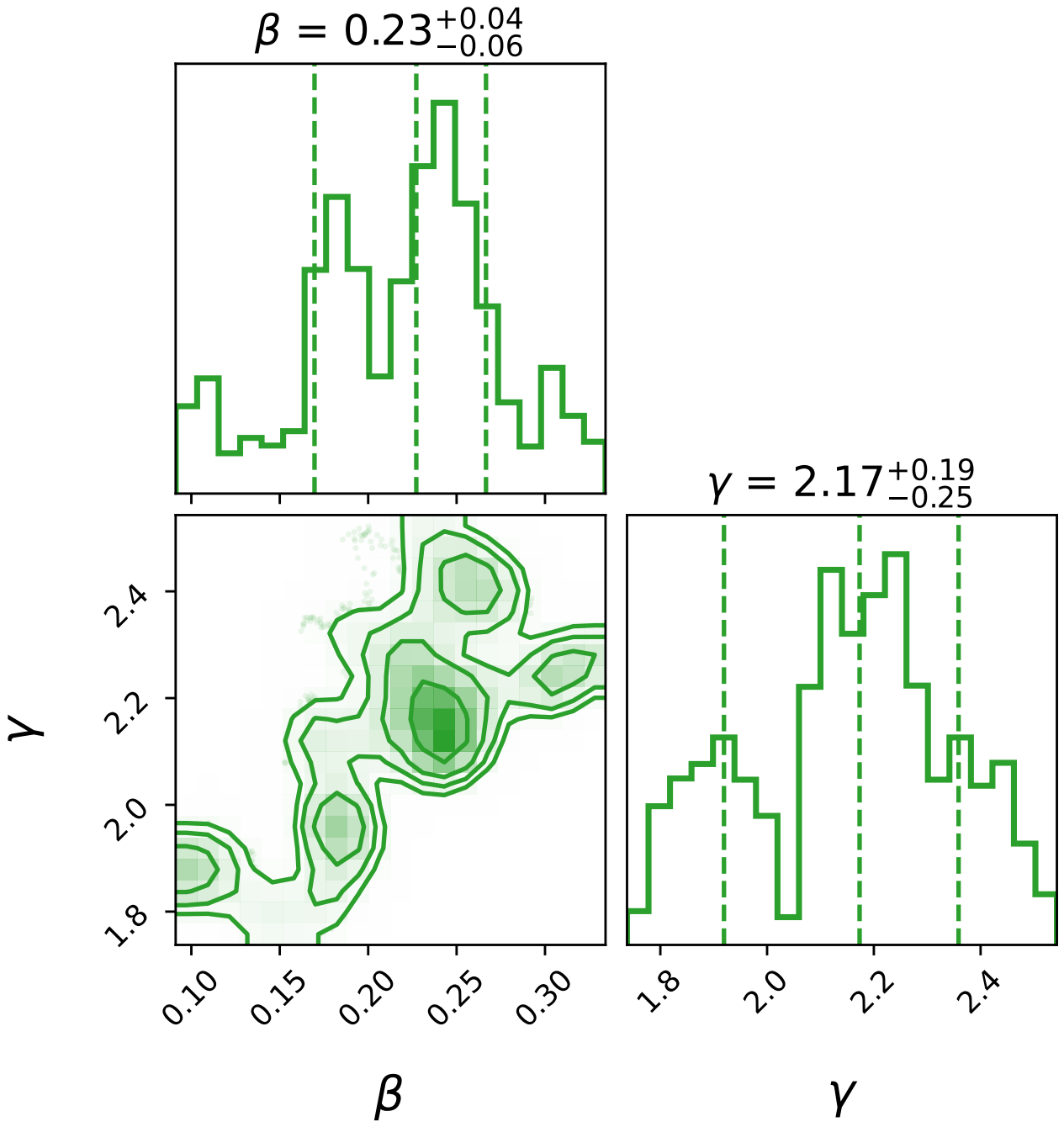}
    \caption{Posterior distributions of $\beta$ and $\gamma$ for the 2D van der Waals magnet CrCl$_3$. $T_c$ is fixed to the Kouvel--Fisher estimate (12.27 K). Metropolis--Hastings sampling yields $\beta = 0.23_{-0.06}^{+0.04}$ and $\gamma = 2.17_{-0.25}^{+0.19}$ (16th, 50th, and 84th percentiles), consistent with 2D XY behaviour.}
    \label{fig:posterior}
\end{figure}

\subsection{Bootstrap and Markov chain Monte Carlo}

Bootstrap resampling is performed within each independent isotherm.
Data indices are sampled with replacement, and each replicate dataset is processed through the same analysis pipeline.
When $T_c$ is locked, bootstrap replicates keep $T_c$ fixed and refine only $\beta$ and $\gamma$.
A Metropolis--Hastings sampler is used to quantify parameter uncertainty \cite{Metropolis1953,Hastings1970}.
The sampler employs a Gaussian random-walk proposal and defines an unnormalised log probability as the negative of the scaling-collapse cost.
When the Gaussian-process module is enabled, the sampler uses the Gaussian-process marginal likelihood \cite{RasmussenWilliams2006}.
The module outputs posterior samples and credible intervals, and fixed random seeds are used by default to support reproducibility.

\subsection{Correction to scaling}

To address systematic deviations from leading scaling behaviour, the framework includes an optional correction-to-scaling term.
The implementation introduces a correction exponent $\omega$ and a correction amplitude, and fits these parameters to $M_s(T)$ and $\chi_0^{-1}(T)$ using bounded non-linear regression.
This module is intended as a diagnostic for crossover behaviour and finite-size effects rather than as a default fitting mode.

\subsection{Gaussian process scaling}

When enabled, Gaussian-process scoring is applied to the scaled dataset defined by
\begin{equation}
X = \mathrm{sign}(x)\,\log_{10}\left|x\right|,\qquad Y = \log_{10}y.
\end{equation}
The engine fits a Gaussian-process regression model using a radial-basis-function kernel with an independent white-noise term.
For each candidate set of $(\beta,\gamma,T_c)$, the model evaluates how probable the scaled magnetisation values are at their corresponding scaled fields, accounting for the covariance and noise. The optimisation favours the parameter set with the highest marginal likelihood \cite{RasmussenWilliams2006}.

\subsection{Quality control and warnings}

The framework records the coefficient of determination and the number of data points used in each high-field regression.
It also tracks the number of populated bins used in the collapse cost.
If data exclusions leave insufficient points or yield an ill-defined objective, the software reports warnings and bypasses optional comparison routines to prevent failures during high-throughput batch processing.

\subsection{Magnetocaloric effect module}

The magnetocaloric module estimates the magnetic entropy change from magnetisation data using the Maxwell relation \cite{PecharskyGschneidner2001,Lyubina2017}.
Isotherms are interpolated onto a uniform magnetic-field grid.
At each fixed field, the derivative $\left(\partial M/\partial T\right)_H$ can be estimated by finite differences. The module also offers a cubic smoothing spline to reduce the effect of measurement noise before differentiation. The entropy change near $T_c$ is sensitive to how this derivative is estimated \cite{Lin2023Gd}.
The derivative is integrated over field using a trapezoidal rule to obtain the field-dependent entropy change.
An exponent associated with the field dependence of the entropy-change maximum is extracted and compared against the value implied by the fitted critical exponents \cite{FrancoConde2008}.

\section{Data availability}
Raw experimental data are available from the authors upon reasonable request.

\section{Code availability}
The software is available on the GitHub repository at https://github.com/jebruary/Auto-beta-gamma-Tc-calculator-for-magnetic-materials.
The repository contains both the graphical user interface and the backend processing engine and is distributed under the MIT license.

\acknowledgments
The authors thank colleagues for discussions and for providing benchmark datasets used in validation. In particular, the authors acknowledge Prof.\ Nujiang Tang and Dr.\ Rui Liang for providing raw magnetisation data of Fe$_5GeTe_2$, as well as Prof.\ Xixiang Zhang and Dr.\ Hanin Algaidi for sharing raw datasets of Fe$_3GaTe_2$. Additionally, the plotting style for Figs.~\ref{fig:sub_a} and \ref{fig:sub_b} was adapted from the "figures4papers" GitHub repository of Mr.\ Chen Liu.
A.\ B.-P.\ acknowledges support from the Generalitat Valenciana (Grant No.\ CIDEGENT/2021/005) and from the Spanish MCIU (Grant No.\ PID2023-149494NB-C31).

\section*{AUTHOR CONTRIBUTIONS}
Z.C. designed and implemented the algorithms, analysed the data, prepared the figures and wrote the first draft. C.C.d.S.D.d.O. and P.B. provided experimental data, tested the software and gave feedback on its implementation. A.B.-P. proposed the initial project, supervised the research and contributed to the physical interpretation of the results.

\section*{COMPETING INTERESTS}
The authors declare no competing interests.

\end{document}